\documentclass{article}
\usepackage[T1]{fontenc}
\usepackage{microtype,amsmath,amssymb,amsthm,mathtools}
\usepackage{booktabs,array,enumitem,graphicx,tikz,flafter}
\usepackage[hidelinks]{hyperref}
\usepackage[nameinlink,noabbrev]{cleveref}
\newtheorem{theorem}{Theorem}[section]
\newtheorem{lemma}[theorem]{Lemma}
\newtheorem{proposition}[theorem]{Proposition}
\newtheorem{corollary}[theorem]{Corollary}
\newenvironment{proofsketch}{\begin{proof}[Proof sketch]}{\end{proof}}
\newcommand{\OPT}{\operatorname{OPT}}
\newcommand{\E}{\mathbb E}
\renewcommand{\Cap}{\operatorname{Cap}}
\newcommand{\OnlyFor}{\operatorname{OnlyFor}}
\newcommand{\ceil}[1]{\left\lceil #1\right\rceil}

\title{Better Bounds for Online Makespan Minimization on Related Machines}
\author{Neel Karia\thanks{\href{mailto:nmk2154@columbia.edu}{\texttt{nmk2154@columbia.edu}}}
\and Clifford Stein\thanks{\href{mailto:cliff@ieor.columbia.edu}{\texttt{cliff@ieor.columbia.edu}}}}
\date{IEOR Department, Columbia University}
\begin{document}
\maketitle
\begin{abstract}
We study the classical problem of online makespan minimization
on related machines without preemption and with immediate, irrevocable assignment. For each $\varepsilon>0$, we give a
deterministic algorithm with a competitive ratio of
$(1+\varphi)e^{1/\varphi}+\varepsilon\approx4.8572+\varepsilon$,
where $\varphi$ is the golden ratio, improving on the bound of
$3+\sqrt8\approx5.8284$ due to Berman, Charikar, and Karpinski.
Our fractional reference schedules use geometric sequences of
makespan guesses with different starting values. After each arrival,
we average their allocations and round the average to obtain
an integral assignment. Each machine's load is at most its
averaged fractional load plus the processing time of its
largest assigned job.

We also obtain a randomized lower bound of
$2.4521$ against an oblivious adversary, improving on the bound
of $2$ due to Epstein and Sgall.
The idea here is to analyze each machine's contribution by
tracking how far apart its assignments are in the given sequence of jobs.
We then combine the contributions of different machines to
obtain a lower-bound inequality valid for every assignment
sequence. Averaging this inequality over the algorithm's
random choices followed by applying an oblivious stopping argument
gives the randomized lower bound.

\end{abstract}

\section{Introduction}\label{sec:introduction}
We study online makespan minimization on $m$ related
machines with known speeds $s_1,\ldots,s_m>0$. This problem is sometimes referred to as online load balancing with the maximum-load objective. A job $j$ of size $p_j>0$
has processing time $p_j/s_i$ on machine $i$. Jobs arrive one
at a time and must be permanently assigned on arrival. The load
of a machine is the sum of the processing times of its assigned
jobs, and the makespan is the maximum machine load. As usual, we measure performance
against an optimal offline assignment which has knowledge of the whole job
sequence in advance. The goal is to obtain an improved constant competitive ratio
independent of the number of machines and jobs.

Berman, Charikar, and Karpinski~\cite{berman1997online} obtained
deterministic and randomized upper bounds of $3+\sqrt8\approx5.8284$
and $\approx4.3111$, respectively, in 1997. Epstein and
Sgall~\cite{ES00} proved a randomized lower bound of $2$ in 2000.
For deterministic algorithms, Ebenlendr and
Sgall~\cite{ebenlendr2015lower} proved a lower bound of $2.564$ in
2015. We improve on the deterministic upper bound of Berman,
Charikar, and Karpinski and the randomized lower bound of Epstein
and Sgall.

For an online algorithm $A$ and an input job sequence $J$, let $C_A(J)$ be the
algorithm's makespan and $\OPT(J)$ the optimal offline makespan. A deterministic online algorithm $A$ is $\rho$-competitive if
$C_A(J)\le\rho\,\OPT(J)$ for every finite job sequence $J$.
For a randomized algorithm against an oblivious adversary,
we require $\E[C_A(J)]\le\rho\,\OPT(J)$ for every fixed finite
input $J$, where the expectation is on the 
random choices of the algorithm. 

Let $N$ denote the number of fractional reference schedules that our algorithm uses (distinct from the actual output schedule) and $d$ be a geometric parameter.

\begin{theorem}[Deterministic upper bound]\label{up:thm:main}
For every integer $N\ge1$ and every $d>1$, the algorithm in
\cref{up:sec:algorithm} satisfies
\begin{equation}\label{up:eq:main}
C_A(J)\le R_N(d)\,\OPT(J)
\qquad\text{for every finite job sequence }J,
\end{equation}
where
\[
R_N(d)=d^N\left(1+\frac{d}{N(d-1)}\right).
\]
In particular, for every $\varepsilon>0$, choosing
$N=\ceil{2/\varepsilon}$ and $d=1+1/(\varphi N)$ gives a
deterministic algorithm with competitive ratio at most
$(1+\varphi)e^{1/\varphi}+\varepsilon$, where
$\varphi=(1+\sqrt5)/2$ and $(1+\varphi)e^{1/\varphi}\approx4.8572$.
\end{theorem}
Already with two reference schedules, taking $d=4/3$ gives
$R_2(4/3)=16/3$. See \cref{app:parameter-details} for the parameter
choice and running time.

\begin{theorem}[Randomized lower bound]\label{lb:thm:main}
The randomized competitive ratio against an oblivious adversary
is at least $\mathcal B\approx2.4521$, the constant described
in \cref{lb:prop:scalar}. For every $\eta>0$, there are a finite
speed vector, an infinite geometric job sequence $p_0,p_1,\ldots$,
and a finite constant $\Gamma_\eta$ with the following property.
For any horizon $n\ge1$, consider the first $n$ arrivals. The
possible stopping prefixes are $I_t=(p_0,\ldots,p_t)$ for $0\le t<n$.
Every randomized online algorithm $A$ satisfies
\[
\max_{0\le t<n}\frac{\E[C_A(I_t)]}{\OPT(I_t)}
\ge \mathcal B-\eta-\frac{\Gamma_\eta}{n}.
\]
\end{theorem}

For each $\eta$, the machine speeds are fixed before $n$ grows.
Letting $n$ go to $\infty$ and then letting $\eta$ tend to $0$ gives the stated
lower bound. The same argument also gives a lower bound greater than $2$ on
six machines.

\begin{corollary}\label{lb:cor:six}
For six machines with speeds
\[
1,\quad \frac23,\quad \frac49,\quad
\frac8{27},\quad \frac8{27},\quad \frac8{27},
\]
the randomized competitive ratio against an oblivious adversary
is strictly greater than $2$.
\end{corollary}
Refer to \cref{app:finite-example} for the proof.

\subsection{Main ideas}

Berman, Charikar, and Karpinski~\cite{berman1997online} use a
geometric sequence of makespan guesses and randomize the initial
guess in their randomized algorithm. We maintain several
\emph{fractional reference schedules}, each with its own geometric
sequence of makespan guesses. A \emph{phase} of a reference schedule
is a maximal sequence of consecutive arrivals during which its guess
stays fixed. Different reference schedules can change phases at
different arrivals. In a reference schedule, a job may
be split among machines. The amount of its size placed on each
machine is its \emph{fractional allocation}. In the actual
schedule, we assign the whole job to one machine.

To see why we use several sequences, fix a job prefix with optimal
makespan $T$. In each sequence, the first guess at least $T$ gives
an upper bound on the guess that the reference schedule uses.
Since the sequences have different starting values, this first
guess may be just above $T$ in one sequence and close to $rT$ in
another, where $r$ is the factor between consecutive guesses.
For each arriving job, we average its fractional allocations on
each machine and use these averages to choose its actual assignment.
This lets us bound the averaged reference load using the average
of the guesses. After every arrival, each machine's actual load
is at most its averaged reference load plus the processing time
of its largest assigned job.

For the lower bound, we consider jobs whose sizes increase
geometrically, just as in \cite{JSSB13}. When a machine receives two jobs close together
in the sequence, the earlier job is still relatively large compared with
the new one. However, if the assignments are farther apart, the earlier
job contributes less relative to the new one. We make use of this
observation to get an inequality showing that no matter how the jobs are assigned, the
ratio of the online makespan to the offline optimum is large
on average over the prefixes. Since it holds for every
assignment sequence, it also holds after averaging over a
randomized algorithm's choices. Hence, some fixed prefix has
a large expected ratio.

\subsection{Related work}

Online makespan minimization on machines dates back to
Graham's analysis of List Scheduling in 1966~\cite{Graham66}, where they obtained an upper bound of $(2-1/m)$ for identical machines.
Since then, many such problems have been studied in the context of scheduling algorithms. We consider the nonpreemptive problem on related machines, where
each machine has a fixed speed (but the speeds are not necessarily identical).
In this model, Aspnes et al.~\cite{AAFPW97} gave the first
constant-competitive deterministic algorithm with a competitive ratio of $8$.
Berman, Charikar, and Karpinski~\cite{berman1997online} improved
the deterministic upper bound to $\approx5.8284$ by maintaining a guess of the optimal
makespan and increasing it when a capacity test failed. At each phase change, they added the new phase's capacity to
each machine's remaining balance from the previous phase. Their
randomized algorithm shifts the sequence of guesses by randomizing
its initial value. Our deterministic algorithm uses several such
sequences and rounds the average fractional allocation after each
arrival. For a broader
overview of online makespan minimization, refer to the survey of
Dwibedy and Mohanty~\cite{dwibedy2022survey}.

There has been a long line of work that uses rounding in scheduling. A popular example that obtains a similar result as our paper is the offline
algorithm of Shmoys and Tardos~\cite{ShmoysTardos1993} for the
generalized assignment problem. Their rounding analysis leads to
an additive error of one job's processing time on each machine.
In online scheduling, Im et al.~\cite{IKPS18} used machine smoothing
and rounding to obtain constant-competitive algorithms for
minimizing the $\ell_q$-norms of machine loads on related machines.
Lattanzi et al.~\cite{LLMV20} combined learned weights with online
rounding for restricted assignment. Li and Xian~\cite{LX21} extended
their prediction scheme to unrelated machines and improved the
online rounding guarantees. In our algorithm,
each makespan guess restricts a job to a suffix of the machines
ordered by speed. Our rounding rule uses this order to ensure that,
after every arrival, each machine's load is at most its averaged
fractional load plus the processing time of the largest job
assigned to it.

Epstein and Sgall~\cite{ES00} proved a randomized lower bound
of $2$ for related machines in 2000. For deterministic algorithms,
Ebenlendr and Sgall~\cite{ebenlendr2015lower} obtained a lower
bound of $2.564$ by bounding how often each machine can receive
a job under a competitive guarantee on every prefix. Our argument
uses the gaps between assignments to bound the sum of the
makespan-to-optimum ratios over all prefixes for every assignment
sequence, which allows us to average over the algorithm's random
choices.

Je\.{z} et al.~\cite{JSSB13} obtained combinatorial and
computer-assisted deterministic lower bounds for a small number of
related machines. We use their construction with geometrically
spaced machine speeds and an equal-speed tail to derive our
general randomized lower bound, but use a different analysis. Our analysis can also give
explicit bounds for fixed machine speeds, such as the
six-machine bound in \cref{lb:cor:six}.

\paragraph{Concurrent work.}
Just as we were about to submit this paper, we learned of the concurrent
work of Chen and Xiao~\cite{ChenXiao2026}. They obtain an alternate deterministic algorithm with a competitive ratio of $(1+\varphi)e^{1/\varphi}$ and prove a randomized lower bound of $e$ as the number of
machines increases. Their randomized lower bound also applies to deterministic algorithms.

\section{An improved deterministic algorithm}\label{sec:deterministic}
We order the machines from slowest to fastest, so that
$0<s_1\le\cdots\le s_m$, breaking ties in a fixed order.
The algorithm maintains a collection of \emph{fractional reference schedules}.
Each one uses a geometric sequence of guesses for the optimal makespan.
The sequences have different starting values, so the reference
schedules can increase their guesses at different times.

When a job arrives, each reference schedule may divide it among
several machines. For each machine, we average the amount of the
arriving job allocated to it by the reference schedules. We then
scan the machines in speed order and assign the whole job to the
first machine $j$ for which the updated fractional total on machines
$1,\ldots,j$ exceeds the actual size assigned to them so far.

\subsection{Fractional allocation at a fixed guess}\label{up:sec:model}\label{up:sec:fractional}
Consider a phase in which a fractional reference schedule uses
makespan guess $G>0$. At the start of the phase, machine $i$
receives fresh capacity $Gs_i$ for allocations in that phase.
Any unused capacity from its previous phase is discarded.
Machine $i$ is \emph{eligible} to receive a fraction of a size-$p$
job if $p\le Gs_i$. Here, note that eligibility depends on the size of the
whole job, whereas the machine's remaining capacity determines how much
of the job it can receive.

To test a guess $G$ for a job prefix $J$, fix a speed threshold
$v\ge0$. In any integral schedule of makespan at most $G$, a
job of size greater than $vG$ must be assigned to a machine
faster than $v$. Following Berman, Charikar, and
Karpinski~\cite{berman1997online}, define
\[
\Cap(v)=\sum_{i:s_i>v}s_i,\qquad
\OnlyFor(v,G,J)=
\sum_{\substack{1\le j\le |J|\\p_j>vG}}p_j.
\]
Here $\OnlyFor(v,G,J)$ is the total size of the jobs that
must use these faster machines, and $G\Cap(v)$ is the total
size they can process in time $G$. We consider $G$ to be
\emph{admissible} for $J$ if the capacity test below passes:
\begin{equation}\label{up:eq:onlyfor}
\OnlyFor(v,G,J)\le G\Cap(v)
\quad\text{for every }v\in\{0,s_1,\ldots,s_m\}.
\end{equation}

A failed capacity test informs us that the current makespan guess is too small
for the jobs so far and must be increased.

\begin{lemma}\label{up:lem:test}
Let $J$ be a finite job prefix and let $G>0$.
\begin{enumerate}
\item If $G\ge\OPT(J)$, then $G$ is admissible for $J$
      \cite[Lemma~1]{berman1997online}.
\item If $G$ is admissible for $J$, then every $G'\ge G$
      is admissible for $J$.
\item If $G$ fails the test for $J$, then it also fails for
      every prefix obtained by appending jobs to $J$.
\end{enumerate}
\end{lemma}

\begin{proof}
The first statement is exactly the capacity condition of Berman, Charikar,
and Karpinski. For the second, fix a threshold $v$. Since
$G'\ge G$, every job counted by $\OnlyFor(v,G',J)$ is also
counted by $\OnlyFor(v,G,J)$. Hence,
\[
\OnlyFor(v,G',J)\le \OnlyFor(v,G,J)
\le G\Cap(v)\le G'\Cap(v).
\]
For the third, let $v$ be a threshold at which $G$ fails for $J$.
Every job extension $J'$ of $J$ clearly satisfies
$\OnlyFor(v,G,J')\ge\OnlyFor(v,G,J)>G\Cap(v)$, so the test
still fails at $v$.
\end{proof}

Each fractional reference schedule places as much of the incoming job as
possible on the slowest eligible machine with space left, then
continues to faster eligible machines as needed. We call this
rule \emph{slowest eligible fill}. It follows Berman, Charikar,
and Karpinski's idea of saving faster machines for jobs that
need them~\cite{berman1997online}. If the capacity test passes
after each arrival, the rule can allocate every job in the phase,
even when no integral schedule of makespan $G$ exists.

\begin{lemma}\label{up:lem:fill}
Fix $G>0$ and start with size capacities $Gs_i$.
If the jobs received satisfy \eqref{up:eq:onlyfor} after every
arrival, then slowest eligible fill fractionally allocates each job completely
without changing earlier allocations.
\end{lemma}
The argument is similar to the slowest-machine integral allocation capacity analysis of
Berman, Charikar, and Karpinski~\cite[Lemma~2]{berman1997online}.
Refer to \Cref{app:fill-proof} for the proof of this result.

\subsection{The online algorithm}\label{up:sec:algorithm}
Fix an integer $N\ge1$ and a real number $d>1$, and let $r=d^N$.
The algorithm keeps $N$ fractional reference schedules, indexed
by $a=0,\ldots,N-1$. The set of guesses available to schedule
$a$ is
\[
\mathcal G_a=\{d^a r^z:z\in\mathbb Z\}
            =\{d^{a+Nz}:z\in\mathbb Z\}.
\]
We use the term $G_a\in\mathcal G_a$ for its current guess. Consecutive
guesses in each sequence differ by a factor of $r$, and every
integer power of $d$ belongs to exactly one sequence.

For the current job, let $f_i^a$ be the fractional size that schedule $a$
allocates to machine $i$. Let $F_i^a$ be the cumulative size that
schedule $a$ has allocated to $i$ so far, including all earlier
phases. The average cumulative size on machine $i$ is
$F_i=N^{-1}\sum_{a=0}^{N-1}F_i^a$. Let $\mu_t$ denote the machine to which the algorithm assigns
job $t$ in  the output integral schedule. The sequence $(\mu_1,\ldots,\mu_t)$ records the integral
schedule after $t$ arrivals, and $A_i$ denotes the total size
assigned to machine $i$. All cumulative sizes are initialized
to zero in the beginning. Dividing $F_i^a$, $F_i$, and $A_i$ by $s_i$ gives the
corresponding loads terms.

To decide where to place the current job, we compare the actual
and averaged fractional sizes on the first $j$ machines. Define
their \emph{prefix excess} by
\[
P_0=0,\qquad P_j=\sum_{h=1}^j(A_h-F_h)
\quad (1\le j\le m).
\]
We will show that after each assignment, $P_j\ge0$ for every $j$. In other words,
the first $j$ machines have received at least as much total size
in the actual schedule as in the averaged fractional schedule.
For $j=m$, we have $P_m=0$, since both cumulative terms account for the sum of sizes of all the jobs until that point.

When the first job arrives, initialize each $G_a$ to the largest
value in $\mathcal G_a$ strictly below $p_1/s_m$. This guess
fails the capacity test because even the fastest machine cannot
finish the job within time $G_a$.

For each arrival $t$, including the first, let $p=p_t$ and
$J=(p_1,\ldots,p_t)$. Perform Steps~1--4 below, using $A_i$ and
$F_i$ for the cumulative sizes before this arrival until they are
updated in Step~4.

\begin{enumerate}[label=\arabic*.]
\item For each reference schedule $a$, test whether its current
guess $G_a$ is admissible for $J$. If it is, keep the guess and
continue the current phase. Otherwise, multiply $G_a$ by $r$
until the test passes, then start a new phase with capacity
$G_as_i$ on each machine $i$.

\item In schedule $a$, machine $i$ is eligible if $p\le G_as_i$.
Allocate the job among the eligible machines from slowest to
fastest, using the remaining capacity of each machine before
moving to the next. Let $f_i^a$ be the size allocated to $i$.

\item For each machine $i$, let $f_i=N^{-1}\sum_{a=0}^{N-1}f_i^a$
be its average allocation. Let $G_{\max}=\max_a G_a$. For the
whole-job assignment, we allow any machine eligible in at least
one reference schedule. Hence, these machines form the suffix
$E_t=\{i:p\le G_{\max}s_i\}$.

\item For each $j=1,\ldots,m$, compute the temporary prefix excess
\begin{equation}\label{up:eq:rounder}
\widetilde P_j=P_j-\sum_{h=1}^j f_h.
\end{equation}
If $\widetilde P_j<0$, the updated fractional size on the first
$j$ machines exceeds the size assigned there so far in the
integral schedule. Set $\mu_t$ to the smallest index $j$ with
$\widetilde P_j<0$ and assign the whole job to machine $\mu_t$.
By \cref{up:lem:rounding}, this index exists and $\mu_t\in E_t$.
Finally, increase $A_{\mu_t}$ by $p_t$ and update
$F_h^a\leftarrow F_h^a+f_h^a$ for every reference schedule $a$
and machine $h$.
\end{enumerate}

\paragraph{Termination and feasibility.}
Fix a reference schedule $a$. Step~1 finds an admissible guess
$G_a$ because $\mathcal G_a$ contains arbitrarily large values
and every guess at least $\OPT(J)$ is admissible by
\cref{up:lem:test}. The same guess passes the test for the jobs
in the current phase, since removing jobs from earlier phases
can only decrease $\OnlyFor$. This holds after each arrival,
so \cref{up:lem:fill} gives $\sum_i f_i^a=p$ for every $a$.
Step~4 uses the averaged allocation to choose machine $\mu_t$
for job $t$. The resulting integral schedule is
$(\mu_1,\ldots,\mu_t)$.

\subsection{The rounding rule}\label{up:sec:rounding}
We show that the rounding rule assigns each job to an eligible
machine. On each machine, the actual size exceeds the fractional
size by at most the size of the largest job assigned there.

\begin{lemma}\label{up:lem:rounding}
Let $1,\ldots,m$ be the machine indices. At each arrival $t$, consider
the arrived job size $p_t>0$, a nonempty eligible suffix
$E_t=\{k_t,\ldots,m\}$, and fractional increments $f_i(t)\ge0$
with $\sum_i f_i(t)=p_t$ and $f_i(t)=0$ outside $E_t$.
Starting from zero, the rounding rule assigns each job to a machine
$\mu_t\in E_t$ and, after every arrival, satisfies
\begin{equation}\label{up:eq:invariant}
P_j=\sum_{h=1}^j(A_h-F_h)\ge0\quad(0\le j\le m),
\qquad P_m=0,
\end{equation}
and
\begin{equation}\label{up:eq:one-job}
A_i\le F_i+M_i,\qquad \text{where}
~M_i=\max\bigl(\{p_u:u\le t,\ \mu_u=i\}\cup\{0\}\bigr).
\end{equation}
Dividing \eqref{up:eq:one-job} by $s_i$ gives the load guarantee.
\end{lemma}

\begin{proof}
We prove the result by induction on the number of arrivals.
Before the first arrival, all cumulative sizes are zero.
Assume the claims hold before arrival $t$. Let $p=p_t$ and
$f_h=f_h(t)$, and use primes for the updated counterparts.

The temporary excesses are
$\widetilde P_j=P_j-\sum_{h\le j}f_h$, with $\widetilde P_0=0$.
Since $\widetilde P_m=-p<0$, there must exist a first negative entry.
For $j<k_t$, no reference increment enters the prefix, so
$\widetilde P_j=P_j\ge0$ by the induction hypothesis. Thus, the first negative index, say
$i^*$, belongs to $E_t$.

Assigning the job to $i^*$ gives
\begin{equation}\label{up:eq:prefix-update}
P'_j=\widetilde P_j+p\,\mathbf1_{\{j\ge i^*\}}.
\end{equation}
For $j<i^*$, this quantity is nonnegative by the choice of $i^*$.
For $j\ge i^*$, its value is
$P_j+p-\sum_{h\le j}f_h\ge P_j\ge0$. Also, $P'_m=0$.

Let $D_h=A_h-F_h$. Since
$\widetilde P_{i^*}<0\le\widetilde P_{i^*-1}$,
\begin{equation}\label{up:eq:selected}
D'_{i^*}=P'_{i^*}-P'_{i^*-1}
=p+\widetilde P_{i^*}-\widetilde P_{i^*-1}<p\le M'_{i^*}.
\end{equation}
For $h\ne i^*$, the induction hypothesis gives
$D'_h=D_h-f_h\le D_h\le M_h=M'_h$.
Thus \eqref{up:eq:one-job} holds for every machine after arrival $t$, and the proof by induction is complete.
\end{proof}

If reference schedule $a$ allocates any part of job $t$ to
machine $i$, then $p_t\le G_a s_i\le G_{\max}s_i$, so
$i\in E_t$. Thus the averaged increments are zero outside
$E_t$. By \cref{up:lem:fill}, each reference schedule allocates
the full size $p_t$ in nonnegative increments. Their averages
are therefore nonnegative and sum to $p_t$, so
\cref{up:lem:rounding} applies at each arrival. Since phase
changes preserve the cumulative sizes $A_i$ and $F_i$, the
guarantee holds after every arrival across the entire stream. Since phase changes preserve $A_i$, $F_i$, and $M_i$, the rounding
guarantee in \cref{up:lem:rounding} holds across all phases.

\subsection{Competitive analysis}\label{up:sec:accounting}\label{up:sec:optimization}\label{up:sec:implementation}
We first bound the averaged fractional load on each machine and
then apply the one-job rounding bound, proving the main upper bound result.

\begin{proof}[Proof of \cref{up:thm:main}]
Fix a nonempty job prefix $J=(p_1,\ldots,p_t)$ and let $T=\OPT(J)$.
For $1\le u\le t$, let $G_a^{(u)}$ be the guess that reference
schedule $a$ uses to allocate job $u$, after the update in Step~1.
For the empty prefix, both the algorithm's makespan and the optimum are zero.

A phase with guess $g$ adds at most $gs_i$ to the size allocated
to machine $i$. Reading backward from job $t$, the guesses used
in the nonempty phases of schedule $a$ form a subsequence of
$G_a^{(t)},G_a^{(t)}/r,G_a^{(t)}/r^2,\ldots$. Thus
\begin{equation}\label{up:eq:ref-load}
F_i^a/s_i\le G_a^{(t)}\sum_{h\ge0}r^{-h}=\frac{r}{r-1}G_a^{(t)}.
\end{equation}

Let $\widehat G_a(T)$ be the smallest guess available to schedule
$a$ that is at least $T$. For every prefix $K$ of $J$, we have
$\OPT(K)\le T\le\widehat G_a(T)$. Thus $\widehat G_a(T)$ passes
the capacity test on every such prefix by \cref{up:lem:test}.

Schedule $a$ starts with a guess below $T$. Each time it increases
its guess, it stops at the first value in its sequence that passes the test.
Since $\widehat G_a(T)$ always passes, the search can stop earlier
but can never go beyond it. Hence
\begin{equation}\label{up:eq:ceil-dominates}
G_a^{(t)}\le\widehat G_a(T).
\end{equation}

Let $h$ be the smallest power of $d$ that is at least $T$. Since
$h/d<T$, we have $T\le h<dT$. The $N$ consecutive powers
$h,dh,\ldots,d^{N-1}h$ belong to different sequences. In each
sequence the preceding guess is at most $d^{N-1}h/r=h/d<T$.
Thus these powers are precisely the $N$ values $\widehat G_a(T)$.
Averaging \eqref{up:eq:ref-load} over the reference schedules
and using \eqref{up:eq:ceil-dominates} gives
\begin{equation}\label{up:eq:average-load}
\begin{aligned}
\frac{F_i}{s_i}
&\le \frac{r}{r-1}\frac{1}{N}\sum_a \widehat G_a(T) = \frac{r}{r-1}\frac{h}{N}\bigl(1+d+\cdots+d^{N-1}\bigr)\\
 &= \frac{r}{r-1}\frac{d^N-1}{N(d-1)}h 
\le \frac{r}{r-1}\frac{r-1}{N(d-1)}dT
 = \frac{rd}{N(d-1)}T.
\end{aligned}
\end{equation}

By \eqref{up:eq:ceil-dominates}, the largest guess used at
arrival $t$ satisfies $\max_a G_a^{(t)}\le d^{N-1}h<rT$.
If job $u\le t$ was assigned to machine $i$, it was eligible
there at arrival $u$. Since the guesses never decrease,
\[
p_u/s_i\le \max_a G_a^{(u)}\le \max_a G_a^{(t)}<rT.
\]
Thus $M_i/s_i\le rT$ for every machine $i$.
Applying \cref{up:lem:rounding} yields
\[
\frac{A_i}{s_i}\le\frac{F_i}{s_i}+\frac{M_i}{s_i}
\le\left[\frac{rd}{N(d-1)}+r\right]T.
\]
Taking the maximum over machines and substituting $r=d^N$ gives the load bound
$C_A(J)\le R_N(d)\OPT(J)$, where
$R_N(d)=d^N(1+d/[N(d-1)])$.
\end{proof}

Finally, we see that the analysis of our algorithm is tight.

\begin{proposition}\label{up:prop:det-tightness}
For every integer $N\ge1$ and every $d>1$, there is a fixed
vector of $\ceil{d/(d-1)}+2$ machine speeds for which the
worst-case competitive ratio of the algorithm in
\cref{up:sec:algorithm} is $R_N(d)$.
\end{proposition}

The idea is to construct an instance where small jobs nearly fill the slow machine
in successive reference phases. The averaged reference schedule
puts only a small fraction of the final large job on that machine,
but the rounding rule assigns it there fully. Thus, both terms
in the upper bound can be approached on the same machine.
For its proof, refer to \cref{app:det-tightness}.

\paragraph{Choice of parameters.}
Fix $r>1$ and set $d=r^{1/N}$. As $N$ approaches $\infty$,
$d$ approaches $1$ and $N(d-1)$ approaches $\log r$, so $R_N(d)$ tends to
$r(1+1/\log r)$. This expression is minimized at
$\log r=1/\varphi$, giving the limiting ratio
$(1+\varphi)e^{1/\varphi}\approx4.8572$.
For every $\varepsilon>0$, taking $N=\ceil{2/\varepsilon}$ and
$d=1+1/(\varphi N)$ gives a competitive ratio of at most
$(1+\varphi)e^{1/\varphi}+\varepsilon$.
\Cref{app:parameter-details} proves this bound and
gives the algorithm's runtime analysis.

\section{An improved randomized lower bound}\label{sec:randomized-lower}
In \cref{lb:sec:model}, we choose geometrically increasing job
sizes and machine speeds so that the offline optimum on each
prefix equals the size of its newest job. On a slow machine,
that job alone takes a long time. On a fast machine used
repeatedly, earlier jobs add to its load, and their contribution
relative to the newest job depends on the gaps between assignments.

In \cref{lb:sec:gaps}, we use these gaps to bound each machine's
contribution to the sum of the makespan-to-optimum ratios.
In \cref{lb:sec:coefficients}, we give every assignment a common
coefficient, so summing over machines gives a bound that holds
no matter how the jobs are assigned. We bound the total penalty in
\cref{lb:sec:analytic} and optimize the limiting bound in
\cref{lb:sec:optimization} to obtain the lower bound of $\mathcal B$.

For each machine vector in the construction, the average ratio
over the first $n$ prefixes turns out at least $B-\Gamma/n$, where
$B$ and $\Gamma$ are independent of $n$. Since it holds for
every assignment sequence, it also holds in expectation. So,
some fixed prefix has expected ratio at least $B-\Gamma/n$,
as shown in \cref{lb:sec:yao}.

\subsection{The geometric input and its offline optimum}\label{lb:sec:model}
We use the finite machine construction of Je\.{z}, Schwartz, Sgall,
and B\'{e}k\'{e}si~\cite[Section~2.2]{JSSB13}, with geometrically
increasing job sizes as in Berman, Charikar, and
Karpinski~\cite{berman1997online} and Epstein and Sgall~\cite{ES00}.

Fix $0<q<1$ and an integer $k\ge1$. The first $k$ machines have
geometrically decreasing speeds. The remaining $L=\ceil{1/(1-q)}$
machines, which we call the tail machines, all have speed $q^k$.
The machine speeds are therefore
\begin{equation}\label{lb:eq:speeds}
1,q,\ldots,q^{k-1},\qquad
\underbrace{q^k,\ldots,q^k}_{L\text{ tail machines}}.
\end{equation}
Note that in this section, we index machines starting at zero, in nonincreasing order of speed. The job $t$ has size $p_t=q^{-t}$ for $t=0,1,\ldots$. Let
$I_t=(p_0,\ldots,p_t)$ denote the prefix ending with job $t$.

\begin{lemma}\label{lb:lem:offline}
Every prefix $I_t$ satisfies $\OPT(I_t)=p_t$.
\end{lemma}
The lemma follows from \cite[Lemma~1]{JSSB13} by taking
$\alpha=1/q$ and $L=\ceil{1/(1-q)}$. (see \Cref{app:lower-proofs}
for the proof)

\subsection{Bounding a machine's accumulated charge}
\label{lb:sec:gaps}
Fix a horizon $n\ge1$ and arbitrary job assignments
$\mu_0,\ldots,\mu_{n-1}$, where $\mu_t$ is the machine receiving
job $t$. Let $n_i$ count the number assignments to machine $i$ and $C_t$
be the makespan after arrival $t$, so $\sum_i n_i=n$.
Since $\OPT(I_t)=p_t$, let the normalized size on machine $i$ be given by
\[
X_i(t)=\sum_{\substack{0\le u\le t\\\mu_u=i}}\frac{p_u}{p_t}
=\sum_{\substack{0\le u\le t\\\mu_u=i}}q^{t-u}.
\]
The normalized contributions of earlier jobs
decrease geometrically as $p_t$ grows. Since the makespan is at least the load
of the machine receiving job $t$ we have,
\begin{equation}\label{lb:eq:chosen-load}
\frac{C_t}{p_t}\ge\frac{X_{\mu_t}(t)}{s_{\mu_t}}.
\end{equation}
Let $\mathcal Q_i=\sum_{0\le t<n:\,\mu_t=i}X_i(t)$ be the
sum of machine $i$'s normalized sizes at arrivals assigned to it,
and call it the accumulated charge. Each job contributes repeatedly
whenever a later job is assigned to the same machine. Summing
\eqref{lb:eq:chosen-load} and regrouping by the assigned machine gives
\[
\sum_{t=0}^{n-1}\frac{C_t}{p_t}
\ge\sum_i\frac{\mathcal Q_i}{s_i}.
\]
When machine $i$ receives a job, an earlier job assigned to $i$
contributes $q^\delta$ to its normalized size, where $\delta$ is
the difference between the two arrival indices. Set $\tau=-\log q$,
so $q^\delta=e^{-\tau\delta}$. The next lemma uses these contributions
to bound $\mathcal Q_i/s_i$ in terms of the number $n_i$ of jobs
assigned to $i$ and the total number $n$ of arrivals. The bound
holds for every choice of the parameter $z\in(0,1)$. This lets us
choose $z$ separately for each machine when we combine the bounds.

\begin{lemma}[Machine charge bound]\label{lb:lem:tangent}
Suppose machine $i$ receives $n_i$ of the first $n$ jobs.
For every $0\le z<1$, its accumulated charge satisfies
\begin{equation}\label{lb:eq:machine-bound}
\frac{\mathcal Q_i}{s_i}
\ge \frac{a(z)}{s_i}n_i
   -\frac{\tau b(z)}{s_i}n
   -\frac{\kappa(z)}{s_i},
\end{equation}
where
\begin{equation}\label{lb:eq:tangent-ab}
a(z)=\frac{1}{1-z}-\frac{z\log z}{(1-z)^2},\qquad
b(z)=\frac{z}{(1-z)^2},\qquad
\kappa(z)=b(z)-\frac{z(1+z)\log z}{(1-z)^3}.
\end{equation}
We call $a(z)/s_i$ the \emph{assignment coefficient},
$\tau b(z)/s_i$ the \emph{horizon penalty coefficient}, and
$\kappa(z)/s_i$ the \emph{startup correction}.
The bound also holds at $z=0$, where we set
$(a(0),b(0),\kappa(0))=(1,0,0)$ by continuity.
\end{lemma}

\begin{proof}
At $z=0$, the bound reduces to $\mathcal Q_i\ge n_i$, since each
assigned job contributes $1$ at its own arrival. Now fix $0<z<1$.
If $n_i=0$, the charge is zero and the right-hand side of
\eqref{lb:eq:machine-bound} is nonpositive, so we are done. Otherwise, let
$0\le t_1<\cdots<t_{n_i}<n$ be the indices of the jobs assigned
to machine $i$.

The job assigned at $t_r$ contributes $1$ at its own arrival and
$q^{t_\ell-t_r}$ at each later assignment $t_\ell$ to machine $i$. For example, if a machine receives jobs at indices $0,2,5$, then
at arrival $5$ the job at index $0$ has predecessor rank $2$ but
contributes $q^5$, since the two arrivals are five indices apart.
Grouping these contributions by predecessor rank $h=\ell-r$ gives
\[
\mathcal Q_i
=n_i+\sum_{1\le r<\ell\le n_i}q^{t_\ell-t_r}
=\sum_{h=0}^{n_i-1}\sum_{\ell=h+1}^{n_i}
  q^{t_\ell-t_{\ell-h}},
\]
where $h=0$ counts each job's own contribution. For $1\le h<n_i$,
the $n_i-h$ pairs of rank $h$ have total distance at most $hn$.
Hence, telescoping gives
\[
\sum_{\ell=h+1}^{n_i}(t_\ell-t_{\ell-h})
=\sum_{\ell=n_i-h+1}^{n_i}t_\ell-\sum_{\ell=1}^{h}t_\ell
\le h(n-1)\le hn.
\]

Fix a predecessor rank $h$ and let $\delta$ be the arrival-index
gap of a pair of that rank. We have bounded the sum of these
gaps, so we seek a lower bound on $q^\delta$ that is linear in
$\delta$. Since $q^\delta=e^{-\tau\delta}$ is convex, a tangent
will give the bound. Set $\theta=-\log z$ and take the tangent at
$\delta_*=h\theta/\tau$. Its height is $q^{\delta_*}=z^h$, which
will let us sum over $h$ using geometric series. Thus, for every
actual gap $\delta$,
\[
e^{-\tau\delta}=q^\delta
\ge q^{\delta_*}-\tau q^{\delta_*}(\delta-\delta_*)
= z^h(1+h\theta-\tau\delta).
\]
Summing over the $n_i-h$ pairs and using their total distance
bound gives
\[
\sum_{\ell=h+1}^{n_i}q^{t_\ell-t_{\ell-h}}
\ge z^h\bigl[(n_i-h)(1+h\theta)-\tau hn\bigr].
\]
For $h=0$, both sides equal $n_i$. For $h\ge n_i$, the left-hand
side is an empty sum and the right-hand side is nonpositive.
We may therefore sum over all $h\ge0$ to obtain
\[
\mathcal Q_i
\ge n_i\sum_{h\ge0}z^h(1+h\theta)
   -\tau n\sum_{h\ge0}hz^h
   -\sum_{h\ge0}hz^h(1+h\theta).
\]
All three series converge absolutely. Using the geometric series
and its first two derivatives, the three sums can be shown to equal $a(z)$,
$b(z)$, and $\kappa(z)$, respectively. The last sum arises because there
are only $n_i-h$ pairs of rank $h$ when $h<n_i$. So, the missing
predecessors near the start give the startup correction $\kappa(z)$.
Dividing by $s_i$ proves \eqref{lb:eq:machine-bound}.
\end{proof}

\subsection{A common assignment coefficient}
\label{lb:sec:coefficients}

The assignment counts $n_i$ depend on the schedule, where
$\sum_i n_i=n$. We seek machine bounds with a common
assignment coefficient $\lambda$, so their assignment terms
sum to $\lambda n$ regardless of how jobs are distributed.

Let $u=b(z)=z/(1-z)^2$. On a machine of speed $s$, the
horizon penalty coefficient is then simply $\tau u/s$, so we
can express the assignment coefficient in terms of the penalty
we pay for it.
Solving for $z$ via rearrangment gives
$z(u)=(\sqrt{1+4u}-1)/(\sqrt{1+4u}+1)$, with $z(0)=0$.
The assignment coefficient then becomes $\mathcal A(u)/s_i$,
where $\mathcal A(u)=a(z(u))$. For $u>0$, we have
\begin{equation}\label{lb:eq:main-constant}
\mathcal A(u)=\frac{1+\sqrt{1+4u}}2+
u\log\frac{\sqrt{1+4u}+1}{\sqrt{1+4u}-1},
\qquad \text{where}~\mathcal A(0)=1.
\end{equation}
For every $u\ge0$, substituting $z=z(u)$ in
\cref{lb:lem:tangent} and using $b(z(u))=u$ and
$a(z(u))=\mathcal A(u)$ gives
\begin{equation}\label{lb:eq:frequency-line}
\frac{\mathcal Q_i}{s_i}
\ge \frac{\mathcal A(u)}{s_i}n_i
   -\frac{\tau u}{s_i}n
   -\frac{\kappa(z(u))}{s_i}.
\end{equation}
\Cref{app:frequency-details} gives the computational details. We now fix a common target $\lambda>1$ and choose
$u_i$ for each machine so that $\mathcal A(u_i)/s_i\ge\lambda$.
Then the assignment terms sum to at least
$\lambda\sum_i n_i=\lambda n$, regardless of how the jobs are
distributed among the machines.

\begin{lemma}[Common-coefficient bound]
\label{lb:lem:common-coefficient}
Fix $\lambda>1$. Set $u_i=0$ when $\lambda s_i\le1$;
otherwise, choose the unique $u_i>0$ satisfying
$\mathcal A(u_i)=\lambda s_i$.
Let $\beta_i=\tau u_i/s_i$ and
$\gamma_i=\kappa(z(u_i))/s_i$ denote machine $i$'s
horizon penalty coefficient and startup correction,
respectively.
Then every horizon $n\ge1$ and every assignment sequence satisfy
\begin{equation}\label{lb:eq:universal}
\sum_{t=0}^{n-1}\frac{C_t}{p_t}\ge Bn-\Gamma,
\qquad \text{where}
~B=\lambda-\sum_i\beta_i,\quad
\Gamma=\sum_i\gamma_i.
\end{equation}
The constants $B$ and $\Gamma$ are independent of the horizon
and assignment sequence.
\end{lemma}

\begin{proof}
The function $\mathcal A$ increases continuously from $1$ to
infinity (see \cref{app:frequency-approximation-proof}).
Thus the positive choices $u_i$ exist and are unique.
When $\lambda s_i>1$, substitution in
\eqref{lb:eq:frequency-line} makes the assignment coefficient
$\mathcal A(u_i)/s_i=\lambda$.
When $\lambda s_i\le1$, the own-job bound gives
$\mathcal Q_i/s_i\ge n_i/s_i\ge\lambda n_i$, because
$\beta_i=\gamma_i=0$.
Both the cases give
\begin{equation}\label{lb:eq:row}
\frac{\mathcal Q_i}{s_i}
\ge\lambda n_i-\beta_i n-\gamma_i.
\end{equation}
Summing it over machines, using $\sum_i n_i=n$, and using
\eqref{lb:eq:chosen-load} proves the claim.
\end{proof}

\subsection{Bounding the sum of the horizon penalty coefficients}
\label{lb:sec:analytic}

Recall that $B=\lambda-\sum_i\beta_i$, where $\beta_i$
is machine $i$'s horizon penalty coefficient.
We choose a finite vector of machine speeds and bound
this value using the fastest machine's parameter $u_0=U$.
Since $s_0=1$, the common assignment coefficient is
$\lambda=\mathcal A(u_0)/s_0=\mathcal A(U)$.

\begin{lemma}[Finite-machine approximation]
\label{lb:lem:finite-approximation}
Fix $U>0$ and $0<q<1$. Set
$\tau=-\log q$, $\lambda=\mathcal A(U)$, and
$k=\ceil{\log\lambda/\tau}$, and use the machine vector
in \eqref{lb:eq:speeds}.
For $0\le i<k$ (geometric machines), choose $u_i$ satisfying
$\mathcal A(u_i)=\lambda q^i$ and put $z_i=z(u_i)$.
Then \eqref{lb:eq:universal} holds for every horizon and
assignment sequence, with
\begin{equation}\label{lb:eq:finite-approximation}
B\ge U+\lambda\left(1-\int_0^U
             \frac{du}{\mathcal A(u)}\right)-\tau U,\qquad
\Gamma=\sum_{i=0}^{k-1}q^{-i}\kappa(z_i)<\infty.
\end{equation}
These constants are independent of the horizon and assignment
sequence.
\end{lemma}

\begin{proofsketch}
By the choice of $k$, we have $\lambda q^i>1$ for $0\le i<k$
and $\lambda q^k\le1$. On the geometric machines, we choose
$\mathcal A(u_i)=\lambda q^i$. Since $\mathcal A$ is strictly
increasing, the parameters $u_i$ decrease from $u_0=U$.
Their horizon penalty coefficients are $\beta_i=\tau q^{-i}u_i$.
On each tail machine, we take $u_i=0$, since its assignment
coefficient $q^{-k}$ is already at least $\lambda$. This gives
$\beta_i=\gamma_i=0$. Thus \cref{lb:lem:common-coefficient}
applies, with $B=\lambda-\sum_i\beta_i$.

We account separately for the fastest machine, whose penalty is
$\beta_0=\tau U$. For each remaining geometric machine
$1\le i<k$, we bound $\beta_i$ by an integral over
$[u_i,u_{i-1}]$. Since $\mathcal A(u_{i-1})/\mathcal A(u_i)=1/q$,
the integral of $\mathcal A'/\mathcal A$ over this interval is
$\log(1/q)=\tau$. Also, $u/\mathcal A(u)$ is increasing, since
$\mathcal A(u)-u\mathcal A'(u)=(1+\sqrt{1+4u})/2>0$.
Thus its value at $u_i$ is the smallest on the interval.
Using $q^{-i}=\lambda/\mathcal A(u_i)$, we obtain
\[
\beta_i
=\lambda\frac{u_i}{\mathcal A(u_i)}
  \int_{u_i}^{u_{i-1}}\frac{\mathcal A'(u)}{\mathcal A(u)}\,du
\le \lambda\int_{u_i}^{u_{i-1}}
  \frac{u\mathcal A'(u)}{\mathcal A(u)^2}\,du.
\]

These intervals are adjacent and lie in $[0,U]$. Since the
integrand is nonnegative, the integral over $[0,U]$ bounds their
sum. Adding the fastest machine's penalty gives
\[
\sum_i\beta_i
\le \tau U+\lambda\int_0^U
   \frac{u\mathcal A'(u)}{\mathcal A(u)^2}\,du
= \tau U+\lambda\int_0^U\frac{du}{\mathcal A(u)}-U,
\]
where the equality follows by integration by parts using
$\mathcal A(U)=\lambda$. Subtracting this value from $\lambda$
gives us the desired bound on $B$. Finally,
$\Gamma=\sum_{i=0}^{k-1}q^{-i}\kappa(z_i)$ is a finite sum,
and each term is finite because $0<z_i<1$. Refer to
\Cref{app:frequency-approximation-proof} for the full calculation.
\end{proofsketch}

\subsection{The balance equation}\label{lb:sec:optimization}

We now choose $U$ to maximize the limiting lower bound.
Define
\[
J(U)=\int_0^U\frac{du}{\mathcal A(u)}.
\]
We first optimize the limiting bound as $\tau\downarrow0$.
After fixing $U$, the finite-machine loss $\tau U$ can be
made arbitrarily small by choosing $q$ sufficiently close to $1$.
By \cref{lb:lem:finite-approximation}, the limiting
lower-bound expression is $U+\mathcal A(U)[1-J(U)]$.
\[
\frac{d}{dU}\bigl(U+\mathcal A(U)[1-J(U)]\bigr)
=1+\mathcal A'(U)[1-J(U)]-\mathcal A(U)J'(U)
=\mathcal A'(U)[1-J(U)],
\]
since $J'(U)=1/(\mathcal A(U))$. As $\mathcal A'(U)>0$, the slope is positive when
$J(U)<1$ and negative when $J(U)>1$.
So $J(U)=1$ is the maximizing choice.
The following proposition shows that the equation
has a unique solution and gives the corresponding
finite-machine guarantee.

\begin{proposition}\label{lb:prop:scalar}
There is a unique $\mathcal B>0$ satisfying
\begin{equation}\label{lb:eq:scalar-root}
J(\mathcal B)=1.
\end{equation}
Its value lies in the range $2.45213895<\mathcal B<2.45213897$.
Setting $U=\mathcal B$ and
$\lambda_*=\mathcal A(\mathcal B)$,
the finite-machine construction gives
$B\ge\mathcal B-\tau\mathcal B$.
\end{proposition}

\begin{proof}
The function $J$ is continuous and strictly increasing, since
$J'(U)=1/\mathcal A(U)>0$. We have $J(0)=0$, and
$\mathcal A(u)\sim 2\sqrt{u}$ implies $J(U)\to\infty$.
Thus there is a unique value $\mathcal B$ for which
$J(\mathcal B)=1$.

By the derivative calculation above, the limiting coefficient
is maximized at $U=\mathcal B$. By that choice,
the term $\mathcal A(U)(1-J(U))$ vanishes, so
\cref{lb:lem:finite-approximation} gives
$B\ge\mathcal B-\tau\mathcal B$ on the finite machine set. Refer to \Cref{app:analytic-verification} for the numerical bounds.
\end{proof}

\subsection{Oblivious stopping and the randomized bound}
\label{lb:sec:yao}

\begin{proposition}[Stopping conversion]\label{lb:thm:conversion}
If \eqref{lb:eq:universal} holds for every assignment sequence,
then every randomized online algorithm has a fixed prefix
$I_t$, $0\le t<n$, with expected makespan-to-optimum ratio
at least $B-\Gamma/n$.
If $B$ and $\Gamma$ are independent of $n$ on a fixed machine
vector, its randomized competitive ratio is at least $B$.
\end{proposition}

\begin{proof}
By fixing the algorithm's random tape $\omega$, we get an assignment
sequence whose prefix decisions do not depend on the
stopping index. Average \eqref{lb:eq:universal} over $\omega$
and use $\OPT(I_t)=p_t$ to obtain
\[
\frac1n\sum_{t=0}^{n-1}
\frac{\E_\omega[C_A(I_t;\omega)]}{\OPT(I_t)}
\ge B-\frac{\Gamma}{n}.
\]
Some fixed prefix attains at least this average, independently
of the realized tape. Letting $n\to\infty$ on the fixed machine
vector proves the second claim.
\end{proof}

To complete the proof of \cref{lb:thm:main}, fix $\eta>0$ and
choose $q\in(0,1)$ close enough to $1$ that
$(-\log q)\mathcal B\le\eta$. With $U=\mathcal B$,
\cref{lb:prop:scalar} gives a finite machine vector with
$B\ge\mathcal B-\eta$. Fix this vector and let $\Gamma_\eta$
be its startup correction. By \cref{lb:thm:conversion}, for
every horizon $n$, each randomized algorithm has a fixed prefix
with expected ratio at least $\mathcal B-\eta-\Gamma_\eta/n$.
Since $\Gamma_\eta$ is independent of $n$, letting $n\to\infty$
gives a lower bound of $\mathcal B-\eta$ on this vector.
As $\eta>0$ was arbitrary, the general randomized competitive
ratio is at least $\mathcal B$.

\section{Open questions}\label{sec:verification}
Our lower-bound proof considers charging one machine at a time. If two
successive jobs assigned to a machine arrive with a large index interval in between, every
job arriving between them must go to another machine. Can we use
these intermediate assignments to prove a stronger randomized
lower bound?

There are a few open questions that remain unresolved. Can we design a randomized
algorithm with a competitive ratio better than $4.311$
from Berman, Charikar, and Karpinski? For deterministic algorithms,
can we improve the lower bound even further, and shrink the gap between the upper bound and the lower bound? Also, it would be interesting to consider how predictions can lead us to useful consistency versus robustness results for this problem.

\label{end:main}
\section*{Acknowledgements}
OpenAI Codex Sol 6.1 helped with developing and refining several of the
mathematical arguments in \Cref{sec:deterministic} and \Cref{sec:randomized-lower}, checking proof steps and boundary
cases, building the verifier code,
and improving the organization of the
manuscript. The authors remain responsible for the correctness
of the arguments and computational results and the accuracy of the references.
\bibliographystyle{plainurl}
\bibliography{references}

@article{AAFPW97,
  author  = {Aspnes, James and Azar, Yossi and Fiat, Amos and Plotkin, Serge and Waarts, Orli},
  title   = {On-line routing of virtual circuits with applications to load balancing and machine scheduling},
  journal = {Journal of the ACM},
  volume  = {44},
  number  = {3},
  pages   = {486--504},
  year    = {1997},
  doi     = {10.1145/258128.258201}
}

@inproceedings{berman1997online,
  title={On-line load balancing for related machines},
  author={Berman, Piotr and Charikar, Moses and Karpinski, Marek},
  booktitle={Algorithms and Data Structures: 5th International Workshop, WADS 1997},
  series={Lecture Notes in Computer Science},
  volume={1272},
  pages={116--125},
  year={1997},
  publisher={Springer},
  doi={10.1007/3-540-63307-3_52}
}

@article{ebenlendr2015lower,
  author  = {Ebenlendr, Tom{\'a}{\v{s}} and Sgall, Ji{\v{r}}í},
  title   = {A lower bound on deterministic online algorithms for scheduling on related machines without preemption},
  journal = {Theory of Computing Systems},
  volume  = {56},
  pages   = {73--81},
  year    = {2015},
  note    = {Published online in 2013},
  doi     = {10.1007/s00224-013-9451-6}
}

@article{ES00,
  author  = {Epstein, Leah and Sgall, Ji{\v{r}}í},
  title   = {A lower bound for on-line scheduling on uniformly related machines},
  journal = {Operations Research Letters},
  volume  = {26},
  number  = {1},
  pages   = {17--22},
  year    = {2000},
  doi     = {10.1016/S0167-6377(99)00062-0}
}

@inproceedings{IKPS18,
author = {Im, Sungjin and Kell, Nathaniel and Panigrahi, Debmalya and Shadloo, Maryam},
title = {Online load balancing on related machines},
booktitle = {Proceedings of the 50th Annual ACM SIGACT Symposium on Theory of Computing},
year = {2018},
isbn = {9781450355599},
publisher = {Association for Computing Machinery},
address = {New York, NY, USA},
doi = {10.1145/3188745.3188966},
pages = {30–-43},
numpages = {14},
location = {Los Angeles, CA, USA},
series = {STOC 2018}
}

@article{JSSB13,
  author  = {Je{\.z}, {\L}ukasz and Schwartz, Jarett and Sgall, Ji{\v{r}}í and B{\'e}k{\'e}si, J{\'o}zsef},
  title   = {Lower bounds for online makespan minimization on a small number of related machines},
  journal = {Journal of Scheduling},
  volume  = {16},
  pages   = {539--547},
  year    = {2013},
  doi     = {10.1007/s10951-012-0288-7}
}

@inproceedings{LX21,
  author    = {Li, Shi and Xian, Jiayi},
  title     = {Online unrelated machine load balancing with predictions revisited},
  booktitle = {Proceedings of the 38th International Conference on Machine Learning},
  series    = {Proceedings of Machine Learning Research},
  volume    = {139},
  pages     = {6523--6532},
  year      = {2021},
  url       = {https://proceedings.mlr.press/v139/li21w.html}
}

@article{Graham66,
  author  = {Graham, Ronald L.},
  title   = {Bounds for certain multiprocessing anomalies},
  journal = {Bell System Technical Journal},
  volume  = {45},
  number  = {9},
  pages   = {1563--1581},
  year    = {1966},
  doi     = {10.1002/j.1538-7305.1966.tb01709.x}
}

@inproceedings{LLMV20,
  author    = {Lattanzi, Silvio and Lavastida, Thomas and Moseley, Benjamin and Vassilvitskii, Sergei},
  title     = {Online scheduling via learned weights},
  booktitle = {Proceedings of the 2020 ACM-SIAM Symposium on Discrete Algorithms},
  pages     = {1859--1877},
  publisher = {SIAM},
  year      = {2020},
  doi       = {10.1137/1.9781611975994.114}
}

@article{dwibedy2022survey,
  author  = {Dwibedy, Debasis and Mohanty, Rakesh},
  title   = {Online List Scheduling for Makespan Minimization: A Review of the State-of-the-art Results, Research Challenges and Open Problems},
  journal = {ACM SIGACT News},
  volume  = {53},
  number  = {2},
  pages   = {84--105},
  year    = {2022},
  doi     = {10.1145/3544979.3544993}
}

@article{ShmoysTardos1993,
  author  = {Shmoys, David B. and Tardos, {\'E}va},
  title   = {An approximation algorithm for the generalized assignment problem},
  journal = {Mathematical Programming},
  volume  = {62},
  pages   = {461--474},
  year    = {1993},
  doi     = {10.1007/BF01585178}
}

@misc{ChenXiao2026,
  author       = {Chen, Tianqi and Xiao, Junwen},
  title        = {Improved Bounds for Online Makespan Scheduling on Related Machines},
  year         = {2026},
  howpublished = {arXiv:2611.38415},
  url          = {https://arxiv.org/abs/2611.38415}
}
\clearpage
\appendix
\renewcommand{\theHsection}{appendix.\arabic{section}}

\section{Additional details for the deterministic upper bound}
\label{app:upper-details}

\subsection{Fractional feasibility}
\label{app:test-proof}\label{app:fill-proof}

\begin{proof}[Proof of \cref{up:lem:fill}]
Suppose, for a contradiction, that the rule fails for the first
time on the index $t$ job of a given phase. Let $J=(p_1,\ldots,p_t)$ be
the job sizes received in this phase, and let $\delta>0$ be the
unplaced portion of $p_t$. If all machines are full, then
$\sum_{j=1}^t p_j=G\sum_{i=1}^m s_i+\delta$, contradicting
the capacity test at $v=0$.

Otherwise, choose a machine $i$ of maximum speed among those
with remaining capacity, and set $v=s_i$. Machine $i$ had
remaining capacity throughout the phase. Hence any job $j$ with
$p_j\le Gv$ was eligible on $i$ and could reach a strictly faster
machine only after filling $i$. Thus every fraction placed on a
machine of speed greater than $v$ belongs to a job of size greater
than $Gv$. Also, $p_t>Gv$, since otherwise the rule could place
more of job $t$ on $i$.

All machines of speed greater than $v$ are full, and their
combined capacity is $G\Cap(v)$. Counting the size placed on
those machines and the additional unplaced size $\delta$ gives us
\[
\OnlyFor(v,G,J)\ge G\Cap(v)+\delta>G\Cap(v),
\]
contradicting the capacity test at $v$.
\end{proof}

\subsection{Parameter choice and running time}
\label{app:parameter-details}\label{app:complexity}

Let $\varphi=(1+\sqrt5)/2$. For any integer $N\ge1$, choose
$d=1+1/(\varphi N)$. Substituting in the bound of
\cref{up:thm:main} gives
\[
R_N(d)
=\left(1+\frac{1}{\varphi N}\right)^N
 \left(1+\varphi+\frac1N\right)
\le (1+\varphi)e^{1/\varphi}+\frac{e^{1/\varphi}}{N}.
\]
Since $e^{1/\varphi}<2$, taking $N=\ceil{2/\varepsilon}$
gives the claimed competitive ratio.

\paragraph{Running time.}
Suppose the $m$ machines are ordered by speed. Let
$P=\sum_{t=1}^n p_t$ be the total size of the first $n$ jobs,
and let $T_1=p_1/s_m$. Counting each arithmetic operation and
comparison as one step, the algorithm processes these jobs in
\[
O\!\left(
  N(1+|\log_r T_1|)
  + Nmn\bigl(n+\log_r(P/p_1)\bigr)
\right)
\]
steps. The first term accounts for initializing the $N$
reference schedules. The second accounts for testing guesses
and assigning jobs.

To initialize schedule $a$, we find the guess $G_0\in\mathcal G_a$
satisfying $G_0<T_1\le rG_0$. Starting at $d^a$, we multiply
or divide by $r$ until we find $G_0$. Since $1\le d^a<r$,
this takes $O(1+|\log_r T_1|)$ steps per schedule.

At arrival $t$, a capacity test for one guess $G$ takes $O(mt)$
steps. For each speed threshold $v$, we scan the first $t$ jobs,
sum the sizes of those exceeding $Gv$, and compare the sum with
$G\Cap(v)$. The values $\Cap(v)$ are computed once from the
ordered speeds.

Each reference schedule has one passing test per arrival.
To count its failed tests, recall that each failure multiplies
the guess by $r$ and that the guess never decreases. Every guess
at least $P/s_m$ passes on every prefix, since the fastest
machine alone can process all $n$ jobs within that time.
Starting from $G_0$, the total number of failed tests is
therefore at most
\[
\left\lceil\log_r\frac{P}{s_mG_0}\right\rceil
\le 1+\left\lceil\log_r\frac{P}{p_1}\right\rceil,
\]
where the inequality follows from $p_1/s_m\le rG_0$.

Thus each of the $N$ schedules performs
$O(n+\log_r(P/p_1))$ tests, each costing at most $O(mn)$
steps. Fractional allocation and averaging take a further
$O(Nm)$ steps per arrival, and rounding takes $O(m)$.
Together these costs give the second term in the running time.

\subsection{Tightness of the deterministic upper bound}\label{app:det-tightness}

\begin{proof}[Proof of \cref{up:prop:det-tightness}]
Let $r=d^N$ and $b=\ceil{d/(d-1)}$. Fix one machine of speed
$1$ and $b+1$ machines of speed $S>r(1+d/(d-1))$.

Index the rounds by $z=-L,\ldots,0$, so the final round always
has index $0$. Set $\delta=d^{-L}$ and choose $L$ large enough
that $\delta<d-1$ and $2N\delta<d^{N-1}$. In round $z$, put
\[
T_z=(1+\delta)d^{z-1},\qquad g_z=d^{z+N-1}.
\]
Start with a job of size $ST_z$, followed by jobs of size at most
$\delta$ and total size $g_z$. In round $0$, reduce this total
to $g_0-2N\delta$ and end with a job of size $p^*=g_0$.

Every prefix ending in round $z$ has optimum $T_z$. The opening
job requires time $T_z$ on a fastest machine. To attain this
bound, pack the opening jobs on $b$ fast machines. In units of
$ST_z$, their sizes in decreasing order are $1,d^{-1},d^{-2},\ldots$.
Before placing $d^{-h}$, the total size packed is
\[
\frac{1-d^{-h}}{1-d^{-1}}\le b(1-d^{-h}),
\]
so some machine has remaining capacity at least $d^{-h}$.
All other jobs fit on the last fast machine, since their total
size is at most
\[
\sum_{j=-L}^{z}g_j+g_z
<g_z\left(\frac{d}{d-1}+1\right)<ST_z.
\]

The opening job makes every guess below $T_z$ fail the capacity
test, while every guess at least $T_z$ passes by \cref{up:lem:test}.
Since $d^{z-1}<T_z<d^z$, the guesses in round $z$ are
$d^z,\ldots,d^{z+N-1}$. After the first round, only the schedule
previously at $d^{z-1}$ changes its guess, advancing to $g_z$.

No opening job is eligible on the slow machine, since $ST_z>g_z$.
Every small job is eligible there, since $\delta=d^{-L}\le d^z$.
In the first round, slowest eligible fill therefore fills the slow
machine in every reference schedule. In each later round, the
only fresh capacity there is $g_z$ in the schedule that changed
its guess. Thus immediately before $p^*$, all slow-machine
capacities are full except for $2N\delta$ in the schedule at $g_0$.

Since an opening job is ineligible on the slow machine in every
reference schedule, it is also ineligible there for the integral
assignment. Only small jobs have been assigned to the slow machine, so
\cref{up:lem:rounding} gives $0\le A_1-F_1\le\delta$.
The final job has size $g_0$ and uses the remaining $2N\delta$
in that reference schedule. Its averaged increment on the slow
machine is $2\delta$, giving
\[
\widetilde P_1=A_1-F_1-2\delta<0.
\]
The rounding rule therefore assigns $p^*$ to the slow machine.

Across all schedules, each power $d^j$, $-L\le j\le N-1$, is
used as a phase guess exactly once. Hence, just before $p^*$,
\[
F_1=\frac1N\sum_{j=-L}^{N-1}d^j-2\delta
   =\frac{r-d^{-L}}{N(d-1)}-2\delta.
\]
The final makespan is at least $A_1+p^*\ge F_1+d^{N-1}$.
Since $\OPT(J)=T_0=(1+\delta)/d$, the resulting lower bound
on the ratio tends, as $L\to\infty$, to
\[
d\left(\frac{r}{N(d-1)}+d^{N-1}\right)=R_N(d).
\]
\end{proof}

\section{Additional details for the randomized lower bound}
\label{app:lower-details}

\subsection{Offline packing}\label{app:lower-proofs}

\begin{proof}[Proof of \cref{lb:lem:offline}]
We reuse the packing construction of
Je\.{z}, Schwartz, Sgall, and B\'{e}k\'{e}si~\cite[Lemma~1]{JSSB13}.
The latest job has size $p_t$ and the fastest speed is one,
so $\OPT(I_t)\ge p_t$. For
$j=0,\ldots,\min\{k-1,t\}$, place job $t-j$, of size
$q^jp_t$, on the speed-$q^j$ machine. Each has processing
time $p_t$. If $t+1\le k$, this places all jobs.

Otherwise the remaining sizes are
$x_0,x_0q,\ldots,x_0q^{t-k}$, where $x_0=q^kp_t$.
Every tail machine has size capacity $x_0$ by time $p_t$.
Suppose the first $r$ remaining jobs have been packed and
the next has size $x=x_0q^r$. Their total packed size is
$(x_0-x)/(1-q)$. Writing $S=1/(1-q)$, the total unused
capacity is
\[
Lx_0-S(x_0-x)=Lx+(L-S)(x_0-x)\ge Lx,
\]
since $L=\ceil S\ge S$. Some tail machine therefore has
at least $x$ unused capacity and can receive the whole next
job. Starting from the empty packing, this proves that all
remaining jobs fit and hence $\OPT(I_t)=p_t$.
\end{proof}

\subsection{The coefficient function and the finite approximation}
\label{app:frequency-details}\label{app:frequency-approximation-proof}

Recall that $u=b(z)=z/(1-z)^2$. This function increases from
zero to infinity on $0\le z<1$, so each $u\ge0$ determines a
unique $z=z(u)$. To obtain the formula for $\mathcal A$, put
$w=1/(1-z)$. Then $u=w^2-w$ and $a(z)=w-u\log z$.
Solving for $w$ gives \eqref{lb:eq:main-constant}, with
$\mathcal A(0)=1$ by continuity. For $u>0$, differentiation gives
\[
\mathcal A'(u)
=\log\frac{\sqrt{1+4u}+1}{\sqrt{1+4u}-1}>0,
\qquad
\mathcal A''(u)=-\frac{1}{u\sqrt{1+4u}}<0.
\]
In particular, $\mathcal A$ is strictly increasing and
$\mathcal A(u)\sim2\sqrt u$ as $u\to\infty$. We will also use
that $u/\mathcal A(u)$ is increasing, since
\[
\mathcal A(u)-u\mathcal A'(u)
=\frac{1+\sqrt{1+4u}}{2}>0.
\]

We now show that the finite coefficient in
\cref{lb:lem:finite-approximation} converges to the expression
optimized in \cref{lb:prop:scalar}. Fix $U>0$, let
$\lambda=\mathcal A(U)$, and write
\[
\mathcal I(U)
=\lambda\int_0^U
  \frac{u\mathcal A'(u)}{\mathcal A(u)^2}\,du
=\lambda J(U)-U.
\]
The equality follows by integration by parts. At the lower
endpoint, $u/\mathcal A(u)\to0$ since $\mathcal A(0)=1$.

The main proof gives
$\sum_{i=0}^{k-1}\beta_i\le\mathcal I(U)+\tau U$.
For the reverse inequality, consider two consecutive parameters
$u_i\le u_{i-1}$. On this interval, $u/\mathcal A(u)$ is at
most its value at $u_{i-1}$. Since
$\log(\mathcal A(u_{i-1})/\mathcal A(u_i))=\tau$, we obtain
\[
\lambda\int_{u_i}^{u_{i-1}}
  \frac{u\mathcal A'(u)}{\mathcal A(u)^2}\,du
\le \lambda\frac{u_{i-1}}{\mathcal A(u_{i-1})}\tau
=\beta_{i-1}
\qquad (1\le i<k).
\]
The same comparison on $[0,u_{k-1}]$ bounds its integral by
$\beta_{k-1}$, because
\[
\log\mathcal A(u_{k-1})
=\log\lambda-(k-1)\tau\le\tau.
\]
When $k=1$, this last interval is all of $[0,U]$. Thus, for
every $k\ge1$,
\[
\mathcal I(U)\le\sum_{i=0}^{k-1}\beta_i
\le\mathcal I(U)+\tau U.
\]
The tail machines have zero penalty. Subtracting from $\lambda$
and writing
\begin{equation}\label{lb:eq:direct-value}
H(U)=U+\mathcal A(U)\bigl(1-J(U)\bigr)
\end{equation}
gives
\begin{equation}\label{lb:eq:two-sided-approximation}
H(U)-\tau U\le B\le H(U).
\end{equation}
Hence $B\to H(U)$ for fixed $U$ as $q\uparrow1$.

\subsection{The lower bound constant and a six-machine example}
\label{app:analytic-verification}\label{app:finite-example}

As $\mathcal A$ is positive and concave,
$1/\mathcal A$ is convex. So, the trapezoidal sum gives an upper
bound on $J(x)$, and the midpoint sum gives a lower bound.
The script \path{verify_analytic_constants.py} shows that
the trapezoidal sum at $x=2.45213895$ is below $1$ and the
midpoint sum at $x=2.45213897$ is above $1$. Since $J$ is
strictly increasing and $J(\mathcal B)=1$, we have
$2.45213895<\mathcal B<2.45213897$.

\begin{proof}[Proof of \cref{lb:cor:six}]
Take $q=2/3$ and $k=3$ in \cref{lb:lem:offline}. This gives
the stated speeds and $\OPT(I_t)=p_t$ for every prefix $I_t$.
Apply \cref{lb:lem:tangent} with
\[
(z_0,z_1,z_2)=\left(\frac5{11},\frac3{11},\frac1{11}\right)
\]
on the three fastest machines and with $z=0$ on each tail machine.

We show that every assignment has coefficient at least
$\lambda=85/28$. For the three fastest machines, substitution
in \eqref{lb:eq:tangent-ab} gives
\[
\min_{0\le i<3}\frac{a(z_i)}{s_i}>\lambda,
\qquad
\log(3/2)\sum_{i=0}^2\frac{b(z_i)}{s_i}<\lambda-2.
\]
Each tail machine has assignment coefficient $27/8>\lambda$
and zero penalty. Thus, over $n$ arrivals, the assignment terms
sum to at least $\lambda n$, while only the three fastest
machines contribute to the horizon penalty. Summing the machine
bounds gives
\[
\sum_{t=0}^{n-1}\frac{C_t}{p_t}\ge Bn-\Gamma,
\qquad
B=\lambda-\log(3/2)\sum_{i=0}^2\frac{b(z_i)}{s_i}>2,
\]
where $\Gamma=\sum_{i=0}^2\kappa(z_i)/s_i$ is independent of $n$.
By \cref{lb:thm:conversion}, the randomized competitive ratio
on this fixed machine vector is at least $B>2$.
\end{proof}

\end{document}